\documentclass[runningheads]{llncs}
\usepackage[a4paper]{geometry}
\usepackage[T1]{fontenc}
\usepackage{lmodern}
\usepackage{amsmath,amsfonts}
\usepackage{tikz}
\usetikzlibrary{arrows.meta}
\usepackage[hidelinks,pdfusetitle]{hyperref}
\title{Fixed-Capacity Time-Series Storage by Index Rotation}
\author{Alexander Gribov \and Daniel Gribov}
\institute{}
\date{}
\begin{document}
\maketitle

\begin{abstract}
Measurements collected at regular intervals over an unknown duration may exceed the available storage. This paper describes a method that preserves the first and latest measurements in a fixed-capacity array whose size is a power of two. Retained measurements are equally spaced, except for a possibly shorter final interval; the spacing increases as the recording grows. Rotating the index bits allows this spacing to double without moving the retained samples. We relate this rotation to the modular indexing of compressing circular buffers and show how to recover the original measurement index from any occupied location. Each incoming measurement requires one array write, and insertion and retrieval by chronological position take constant time.
\end{abstract}

\section{Introduction}
Measurements of processes whose duration is not known in advance must often be recorded within a fixed memory budget. Storing every measurement can exhaust that budget before the process ends, while retaining only the most recent measurements loses the earlier history. The goal is to preserve the first and latest measurements and to keep the earlier retained measurements equally spaced. Measurements continue at the original rate while the spacing between retained samples increases as needed.

Battery-capacity testing illustrates this need. The usable capacity and discharge rate under the chosen load may not be known precisely in advance, and tests can last from a few hours to several weeks depending on battery size and discharge conditions. BatteryInsight~\cite{batteryinsight} uses the method presented here to retain a discharge history within a fixed storage capacity. Integrating discharge current as measurements arrive gives an estimate of the charge delivered over the test. The retained samples describe the shape of the discharge curve.

This paper presents a rotation-based implementation of progressive thinning in an array whose capacity is a power of two. When the array is full and the retained sequence needs another slot, the method keeps every other stored sample, starting with the first, and doubles the grid spacing. The retained samples stay in their existing memory locations. The indexing uses the even--odd partition of the radix-two fast Fourier transform described in Section~12.2 of~\cite{NumericalRecipes}.

The compressing circular buffer uses modular indexing to thin samples without moving them~\cite{gunther2014compressing}. Here, cyclic bit rotation gives a direct implementation for all locations of a power-of-two array, together with a rule that preserves the latest measurement. Section~\ref{sec:related} relates the two address mappings.

\section{Algorithm}
\label{sec:algorithm}
The chronological position of a retained sample is called its \emph{logical index}. Halving changes these indices, while the samples remain in their existing array locations. A mapping from logical indices to storage locations is used to access the retained sequence and to insert new samples.

\subsection{Index Mapping}
Let $x_0,x_1,\ldots$ be measurements taken at equal time intervals, and let $N=2^n$ be the array capacity, where $n\in\mathbb{N}$.\footnote{We use $\mathbb{N}=\{1,2,\ldots\}$. Some authors include zero.} Let $s$ denote the number of samples in the retained sequence, with $0\leq s\leq N$, and $k$ the number of halvings. Let $m$ denote the zero-based index of the current measurement $x_m$ in the original input sequence.

The \emph{current sampling grid} consists of the input indices that are multiples of $2^k$. Each halving doubles the spacing between grid points, so after two halvings the grid indices are $0,4,8,12,\ldots$. After processing $x_m$, the samples with logical indices $0\leq i<s-1$ are the grid samples $x_{i2^k}$. The last sample is always $x_m$, even when $m$ falls between grid points. For $s\geq2$, the last index satisfies $(s-2)2^k<m\leq(s-1)2^k$, so the final interval is positive and no larger than the regular interval. The latest index $m$ must also be saved, since $s$ and $k$ do not in general determine it. The starting time and original measurement interval then determine all sample times.

For each integer $k\geq0$ and each logical index $0\leq i<N$, let $R_k(i)$ denote the physical array index assigned to $i$ after $k$ halvings. Writing $i=\sum_{j=0}^{n-1}b_j2^j$ with $b_j\in\{0,1\}$, define
\[
R_k(i)=\sum_{j=0}^{n-1}b_j\,2^{(j+k)\bmod n}.
\]
Thus bit $j$ moves to position $(j+k)\bmod n$, a cyclic left rotation of the $n$-bit index. In particular, $R_0(i)=i$ and $R_{k+n}(i)=R_k(i)$.

If an $n$-bit rotation is unavailable, let $r=k\bmod n$. For $r=0$, use $R_k(i)=i$; otherwise,
\[
R_k(i)=\bigl((i\ll r)\mathbin{\&}(N-1)\bigr)\mathbin{|}\bigl(i\gg(n-r)\bigr).
\]
Here $\ll$ and $\gg$ are logical shifts, and $\&$ and $|$ denote bitwise AND and OR, respectively. The mask $N-1$ keeps the lowest $n$ bits; the right shift places the leading $r$ bits at the right end.

\subsection{Insertion and Halving}
\begin{samepage}
If the last measurement is off the sampling grid, the next measurement overwrites its slot. Otherwise, the method opens a new logical slot, halving the retained count first if the array is full.

Initially, $s=0$ and $k=0$. Process each incoming measurement $x_m$ as follows:
\begin{enumerate}
\item If $s>0$ and the previous measurement index $m-1$ is not divisible by $2^k$, overwrite location $R_k(s-1)$ with $x_m$, record $m$ as the latest measurement index, and finish. Leave $s$ and $k$ unchanged.
\item A new logical slot is needed. If the array is full ($s=N$), set $s=N/2$ and increase $k$ by one. This doubles the sampling interval and retains the samples whose old logical indices are even.
\item Write $x_m$ at location $R_k(s)$, increase $s$ by one, and record $m$ as the latest measurement index.
\end{enumerate}
\end{samepage}
Step~1 uses $m-1$ because the choice depends on the last stored sample. An off-grid sample is replaced directly in its existing slot, without changing the count or checking whether the array is full. When the array is empty or the last sample is on the grid, steps~2 and~3 write $x_m$ at the next logical index $s$, halving the retained sequence first if the array is full. For spacing four, $x_{17}$ starts a new slot after $x_{16}$; $x_{18},x_{19},x_{20}$ then overwrite that slot in turn.

\subsection{Inverse Mapping}
\label{sec:inverse-mapping}

After processing $x_m$, the occupied locations are $0\leq p<s$ if $k=0$ and $0\leq p<N$ if $k>0$. For any such $p$, rotate its $n$ bits to the right by $k\bmod n$ positions to obtain $i=R_k^{-1}(p)$. If $i<s$, it is the logical index in the retained sequence. The sample at $p$ is $x_t$, with original input index
\[
t=
\begin{cases}
    i2^k, & 0\leq i<s-1,\\
    m, & i=s-1,\\
    R_1(i)\,2^{k-1}, & s\leq i<N,\ k>0.
\end{cases}
\]
In the last case, the sample at $p$ remains from the preceding grid, so its logical index on that grid is $R_{k-1}^{-1}(p)$. Rotating $i=R_k^{-1}(p)$ one bit to the left undoes one step of the right rotation, giving $R_{k-1}^{-1}(p)=R_1(i)$.

\subsection{Correctness}
To see why halving requires no movement of samples, consider a new logical index $i<N/2$. Its leading bit is zero, so one left rotation gives $2i$. Consequently,
\[
R_{k+1}(i)=R_k(2i), \qquad 0\leq i<N/2.
\]
The new logical index $i$ therefore refers to the same location as the old logical index $2i$. This halving uses the same even--odd partition as the radix-two FFT~\cite{NumericalRecipes}. The FFT computes transforms of both subsequences; here, the even-indexed subsequence is retained.

Rotation is a permutation of the storage locations, so a write changes only the selected logical slot. Step~1 changes only the last sample; Step~3 writes at logical index $s$ without affecting the samples at indices $0,\ldots,s-1$. Discarded values need not be cleared; their locations are overwritten as new samples are stored. The first sample remains at logical index zero and storage location zero.

We verify the sample times by induction on $m$. After $x_0$, $s=1$ and $k=0$, so there is no interval. Since $N\geq2$, Step~3 appends $x_1$ and raises $s$ to $2$. The first interval has length one.

For $m\geq2$, assume the invariant holds before $x_m$ arrives, with $s\geq2$ samples and grid spacing $d=2^k$. Let $s'$ be the count afterward. The sample just before the last one has input index $(s-2)d$. If $m-1$ is off the grid, the final gap is at most $d-1$. Step~1 overwrites the last slot, so $s'=s$ and the gap grows by one to at most $d$. If $m-1$ is on the grid, the bound gives $m-1=(s-1)d$. When $s<N$, Step~3 appends $x_m$, giving $s'=s+1$ and a final gap of one.

If a new slot is needed with $s=N$, then $m=(N-1)d+1$. Halving retains $x_{2id}$ for $0\leq i<N/2$, ending at input index $(N-2)d$. The final interval has length $d+1$, at most the new spacing $2d$. Step~3 raises the count from $N/2$ to $s'=N/2+1$. Thus $2\leq s'\leq N$, and one halving suffices even for $N=2$.

\subsection{Example}
Consider an array with eight locations, initially holding $x_0,\ldots,x_7$. When $x_8$ arrives, halving retains $x_0,x_2,x_4,x_6$ in place (Figure~\ref{fig:first-halving}). The new sample uses logical index $4$, which selects location $1$ and overwrites $x_1$.

\begingroup
\setlength{\intextsep}{4pt}
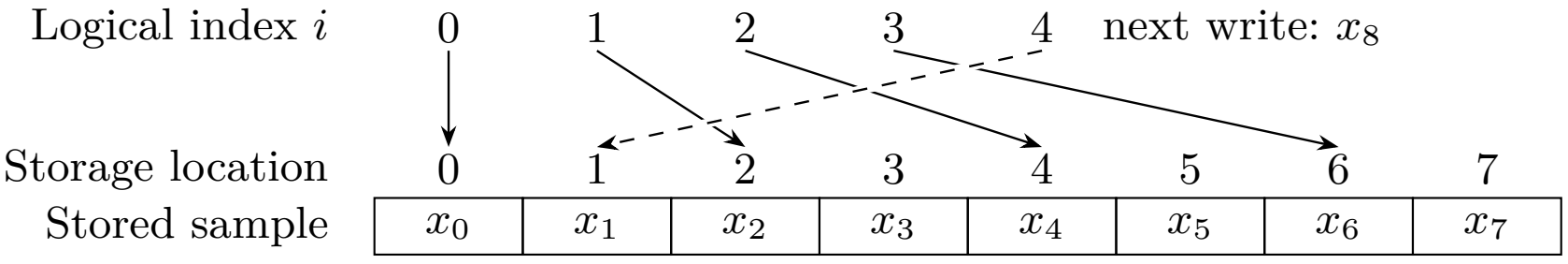
\begin{figure}[!ht]
\centering
\setlength{\abovecaptionskip}{4pt}
\begin{tikzpicture}[
  x=1.05cm, y=1cm, font=\small,
  every node/.style={inner sep=1.5pt},
  mapping/.style={-{Stealth[length=1.5mm,width=1.1mm]}, line width=0.45pt}
]
\node[anchor=east] at (-0.75,1.4) {Logical index $i$};
\node[anchor=east] at (-0.75,0.4) {Storage location};
\node[anchor=east] at (-0.75,0) {Stored sample};
\foreach \i in {0,...,7} {
  \node (location\i) at (\i,0.4) {$\i$};
  \draw[line width=0.4pt] (\i-0.5,-0.2) rectangle (\i+0.5,0.2);
  \node at (\i,0) {$x_{\i}$};
}
\foreach \i in {0,...,4}
  \node (logical\i) at (\i,1.4) {$\i$};
\node[anchor=west] at (4.35,1.4) {next write: $x_8$};
\foreach \i/\j in {0/0,1/2,2/4,3/6}
  \draw[mapping] (logical\i.south) -- (location\j.north);
\draw[mapping,dashed,preaction={draw=white,line width=1.8pt}]
  (logical4.south) -- (location1.north);
\end{tikzpicture}
\caption{First halving, before writing $x_8$. Solid arrows identify retained samples; the dashed arrow marks the next write. Arrows show index mappings, not movement of samples.}
\label{fig:first-halving}
\end{figure}
\endgroup

Measurement $x_9$ uses logical index $5$ at location $3$, where $x_{10}$ replaces it. Likewise, $x_{12}$ replaces $x_{11}$. Storing $x_{13}$ at location $7$ raises the count to eight. At spacing two, index $13$ is off the grid, so $x_{14}$ overwrites that slot. Index $14$ is on the grid, so $x_{15}$ needs a new slot. Halving again leaves $x_0,x_4,x_8,x_{12}$ at locations $0,4,1,5$. Measurement $x_{15}$ is written at $R_2(4)=2$, where $x_{16}$ replaces it.

After halving, samples in locations not yet overwritten remain readable and temporarily provide finer temporal resolution over part of the recording. In the eight-location example, after $x_{10}$, samples $x_5$ and $x_7$ remain available. Together with the retained samples, they give unit spacing from $x_4$ through $x_8$, while the latest interval from $x_8$ to $x_{10}$ has spacing two. This additional detail disappears as the locations are overwritten.

\section{Computational Cost}
\label{sec:cost}
The bounds assume fixed-size samples and constant-time operations on word-sized integers. Processing each incoming measurement by Steps~\mbox{1--3} requires one write to an array element and a fixed number of index and state updates. Halving changes only $s$ and $k$. Therefore, insertion, retrieval of one sample, and halving each take $O(1)$ time in the worst case. Reading all $s$ retained samples takes $O(s)$ time.

Storage consists of $N$ sample values and $O(1)$ auxiliary machine words for $s$, $k$, $m$, and the fixed array and timing parameters. Sample locations and times are reconstructed from this state.

\section{Relationship to Existing Methods}
\label{sec:related}
\subsection{Compressing Circular Buffers}
The compressing circular buffer described in Section~3 of~\cite{gunther2014compressing} also increases the sampling interval by successive factors of two without relocating retained samples. Its thinning version uses an odd capacity greater than one, denoted here by $N_G$, and the index mapping
\[
G_k(i)=(i2^k)\bmod N_G,\qquad 0\leq i<N_G.
\]
Since $2^k$ and $N_G$ are relatively prime, this mapping permutes the storage locations. When the interval doubles, the samples at even logical indices form the new grid and stay in place. As the new grid fills, incoming grid samples overwrite the old odd-indexed samples.

In Section~4 of~\cite{gunther2014compressing}, Gunther observes that a buffer of size $2^n-1$ returns to its original address order after $n$ halvings. To compare its addresses with those of an array of size $N=2^n$, take $n\geq2$ and set $N_G=N-1$. After the same number $k$ of halvings, the two address mappings satisfy
\[
R_k(i)=
\begin{cases}
G_k(i), & 0\leq i<N-1,\\
N-1, & i=N-1.
\end{cases}
\]
Doubling $i$ shifts its bits one place to the left. If the leading bit is zero, a left rotation also gives $2i$. If it is one, doubling gives that bit weight $2^n=N$. Rotation puts it at the right end with weight $1$, so the rotated index is $2i-(N-1)$. In either case, one rotation doubles the index modulo $N-1$, as in the perfect out-shuffle of $2^n$ cards described on pages~177--178 of~\cite{Diaconis_1983}. Starting from $R_0(i)=i$, after $k$ rotations we therefore have $R_k\left(i\right)\bmod\left(N-1\right)=\left(i2^k\right)\bmod\left(N-1\right)$ for every $k\geq0$.

If $i<N-1$, at least one of its $n$ bits is zero. The rotated index still contains a zero, so it lies between $0$ and $N-2$ and equals the remainder $G_k(i)$. The index $N-1$ consists entirely of ones and stays fixed under every rotation. The algorithm uses this extra location when it writes $x_{13}$ at $R_1(7)=7$ in the eight-location example.

Both methods provide constant-time updates and indexed retrieval. No timing comparison is made here. The constant-time mappings in Section~6 of~\cite{gunther2014compressing} also handle mixed sampling intervals. The resulting chronological view includes the finer samples that have not yet been overwritten. Here, the main view is a uniform grid with a possibly shorter final interval, while the additional samples remain available as described in the example. Retaining the latest measurement is a separate choice: the same rotation mapping also supports strictly uniform thinning.

Infinity Sampler~\cite{infinitysampler} uses a power-of-two buffer and reserves location zero for $x_0$. Each later sample $x_m$ that it accepts goes to location $1+((m-1)\bmod (N-1))$. This gives Gunther's remainder $m\bmod(N-1)$, with a zero remainder assigned to location $N-1$. For any even $N$, doubling permutes the $N-1$ positive locations because $N-1$ is odd. For $N=2^n$, the grid sample $x_{i2^k}$ has address $R_k(i)$ for every $0\leq i<N$. With eight slots, Infinity Sampler skips $x_9$, while the method in Section~\ref{sec:algorithm} keeps it until $x_{10}$ arrives.

\subsection{Other Methods}
A circular buffer supports constant-time updates but retains only a recent window. Repeated thinning can retain the first sample and double the sampling interval when storage fills. If the surviving samples are copied into consecutive locations, each halving requires $O(N)$ work. Index rotation performs this halving without copying samples.

DStream's steady algorithm provides constant-time updates without moving retained samples~\cite{moreno2024structured}. It selects incoming samples using the number of trailing zeros in their one-based indices and assigns locations by a hierarchical indexing rule. Its policy bounds gaps across the history but does not guarantee retention of the first or latest measurement. Downstream implements this policy and policies that favor older or newer samples. Its Python library also implements the compressing circular buffer~\cite{yang2025downstream}.

Sections~7.1 and~7.2 of~\cite{moreno2024structured} report that the 2024 DStream implementation recovers the input indices at all $N$ locations in an $O(N)$ pass and identify lookup at a single location as future work. The inverse mapping in Section~\ref{sec:inverse-mapping} recovers the input index at any occupied location in $O(1)$ time, even for a sample from the preceding grid.

\section{Conclusion}
Index rotation implements progressive thinning in a power-of-two array without relocating retained measurements. The method uses every array location, preserves the first and latest measurements, and performs exactly one array write per incoming measurement. Halving changes only the retained sample count and rotation parameter. Insertion, halving, retrieval by chronological index, and reconstruction of the original input index from any occupied storage location take constant time.

The method shares the thinning principle of Gunther's compressing circular buffer~\cite{gunther2014compressing}, which supports arbitrary odd capacities greater than one. Restricting the capacity to a power of two allows the index mapping to use cyclic bit rotation, avoiding modular arithmetic on sample indices.

\section*{Acknowledgments}
The authors acknowledge using ChatGPT~\cite{openaichatgpt}.

\bibliographystyle{IEEEtran}
\bibliography{FixedCapacityTimeSeriesStorageByIndexRotation.bib}

\end{document}